\documentclass[
  reprint,
  amsmath,amssymb,
  aps,
  prb,
  superscriptaddress
]{revtex4-2}
\usepackage{stix}
\usepackage{graphicx}
\usepackage{xcolor}
\usepackage{comment}
\usepackage{amsmath}
\usepackage{bm}
\usepackage{mathtools}
\usepackage{braket}
\definecolor{webblue}{HTML}{2D3092}
\usepackage[colorlinks, urlcolor=webblue, citecolor=webblue, linkcolor=webblue]{hyperref}
\usepackage[capitalize]{cleveref}
\usepackage{tikz}
\usepackage{chemformula}
\usepackage{placeins}
\usepackage{tikz}
\usepackage{sidecap}
\usepackage[anchor=SM]{suppcites}

\newif\ifsuppactive
\makeatletter
\newif\ifsupp@used
\DeclareRobustCommand\suppname{%
\ifsuppactive%
  Section%
\else%
  \ifsupp@used%
    SM~\cite{SM}%
  \else%
    Supplemental Material (SM~\cite{SM})%
    \global\supp@usedtrue%
  \fi%
\fi%
}
\DeclareRobustCommand\suppnames{%
\ifsuppactive%
  Sections%
\else%
  \ifsupp@used%
    SMs~\cite{SM}%
  \else%
    Supplemental Materials (SMs~\cite{SM})%
    \global\supp@usedtrue%
  \fi%
\fi%
}
\DeclareRobustCommand\suppfig{%
\ifsuppactive%
  Fig.%
\else%
  \ifsupp@used%
    SM~\cite{SM}%
  \else%
    Supplemental Material (SM~\cite{SM})%
    \global\supp@usedtrue%
  \fi%
\fi%
}
\DeclareRobustCommand\suppfigs{%
\ifsuppactive%
  Figs.%
\else%
  \ifsupp@used%
    SMs~\cite{SM}%
  \else%
    Supplemental Materials (SMs~\cite{SM})%
    \global\supp@usedtrue%
  \fi%
\fi%
}
\DeclareRobustCommand\Suppfig{%
\ifsuppactive%
  Figure%
\else%
  \ifsupp@used%
    SM~\cite{SM}%
  \else%
    Supplemental Material (SM~\cite{SM})%
    \global\supp@usedtrue%
  \fi%
\fi%
}
\DeclareRobustCommand\Suppfigs{%
\ifsuppactive%
  Figures%
\else%
  \ifsupp@used%
    SMs~\cite{SM}%
  \else%
    Supplemental Materials (SMs~\cite{SM})%
    \global\supp@usedtrue%
  \fi%
\fi%
}
\makeatother
\crefname{suppsection}{\suppname}{\suppnames}
\Crefname{suppsection}{\suppname}{\suppnames}
\crefname{suppfigure}{\suppfig}{\suppfigs}
\Crefname{suppfigure}{\Suppfig}{\Suppfigs}
\newcommand{\supplement}[1]{%
  \suppactivetrue
  \onecolumngrid% balances the two columns of the current page (ltxgrid)
  \clearpage%
  \title{#1}%
  \maketitle%
  \setcounter{equation}{0}%
  \setcounter{figure}{0}%
  \setcounter{table}{0}%
  \setcounter{page}{1}%
  \makeatletter%
  \renewcommand{\thesection}{S\arabic{section}}%
  \renewcommand{\thesubsection}{\Alph{subsection}}%
  \renewcommand{\theequation}{S\arabic{equation}}%
  \renewcommand{\thefigure}{S\arabic{figure}}%
  \renewcommand{\thetable}{S\Roman{table}}%
  \renewcommand{\thepage}{S\arabic{page}}%
  \numberwithin{figure}{section}%
  \numberwithin{table}{section}%
  \numberwithin{equation}{section}%
  \crefalias{section}{suppsection}%
  \crefalias{subsection}{suppsection}%
  \crefalias{figure}{suppfigure}%
  \makeatother%
  \onecolumngrid%
}
\makeatletter
\def\maketitle{
\@author@finish
\title@column\titleblock@produce
\suppressfloats[t]}
\makeatother

\let\oldcite\cite
\renewcommand{\cite}[1]{\if\relax\detokenize{#1}\relax\textbf{\color{red}[?]}\else\oldcite{#1}\fi}

\usepackage{iftex}
\ifluatex
\usepackage{lua-ul}

\else
\usepackage[normalem]{ulem}
\fi

\def\rthree{\sqrt{\smash{3}\vphantom{-}}}
\newcommand{\ketbra}[2]{\ket{#1}\!\bra{#2}}
\newcommand{\Tr}{\mathrm{Tr}}
\newcommand{\prlparagraph}[1]{\textit{#1}---}

\newcommand{\myhexagon}[1]{\begin{tikzpicture}
   \newdimen\R
   \R=#1
   \draw (0:\R) -- (120:\R) -- (240:\R) -- cycle;
\end{tikzpicture}}

\newcommand{\paperTitle}{Exchange dictates the phase diagram of twisted bilayer \ch{MoTe2}}

\begin{document}

\title{\paperTitle}

\author{Lennart Klebl}
\email{lennart.klebl@uni-wuerzburg.de}
\affiliation{Institute for Theoretical Physics and Astrophysics and Würzburg-Dresden Cluster of Excellence ctd.qmat, University of Würzburg, 97074 Würzburg, Germany}

\author{Salahudin V. Smailagi\'c}
\affiliation{Institute for Theoretical Physics and Astrophysics and Würzburg-Dresden Cluster of Excellence ctd.qmat, University of Würzburg, 97074 Würzburg, Germany}

\author{Ammon Fischer}
\affiliation{Center for Computational Quantum Physics (CCQ), The Flatiron Institute, New York, New York 10010, USA}

\author{Julian May-Mann}
\affiliation{Leinweber Institute for Theoretical Physics, Stanford University, Stanford, CA 94305, USA}

\author{Andrew J.~Millis}
\affiliation{Department of Physics, Columbia University, New York, NY 10027, USA}
\affiliation{Center for Computational Quantum Physics (CCQ), The Flatiron Institute, New York, New York 10010, USA}
\author{Ronny Thomale}
\affiliation{Institute for Theoretical Physics and Astrophysics and Würzburg-Dresden Cluster of Excellence ctd.qmat, University of Würzburg, 97074 Würzburg, Germany}

\author{Tobias Helbig}
\email{helbig@stanford.edu}
\affiliation{Leinweber Institute for Theoretical Physics, Stanford University, Stanford, CA 94305, USA}

\date{\today}

\begin{abstract}
Transport experiments on twisted bilayer \ch{MoTe2} reveal superconductivity near fractional and reentrant integer quantum anomalous Hall states within the first moir\'e Chern band. Starting from a spin-valley-polarized normal state, we perform functional renormalization group calculations to show that the superconducting and density-wave instabilities in neighboring regions of our phase diagram share a common microscopic origin. The exchange component of the dual-gated Coulomb repulsion enhances particle-hole bond fluctuations that drive a bond order with moir\'e Kekul\'e character. Across a range of momentum transfers, these fluctuations also supply the dominant Cooper-channel attraction for topological superconductivity with competing chiral $p$- and $f$-wave pairing. The conventional direct-channel random phase approximation misses the bond fluctuations central to this mechanism. At the representative hole filling $2/3$, self-consistent Hartree--Fock calculations yield a commensurate Kekul\'e-Y anomalous Hall crystal, providing a candidate explanation for the nearby reentrant Hall response.
\end{abstract}

\maketitle

\prlparagraph{Introduction}%
Twisted homobilayer TMDs have become a versatile platform for realizing unconventional quantum phases and studying their evolution from weak-to-strong coupling in a broad range of twist angles~\cite{xia2026bandwidthtuned,guo2025angle,sun2026twistangledependent,xia2026extended}. Recent experimental studies of twisted bilayer \ch{MoTe2} (\ch{tMoTe2}) and \ch{WSe2} (\ch{tWSe2}) have revealed that the large twist angle limit of both materials is governed by a fascinating interplay of magnetic order and superconductivity at moderate coupling strength~\cite{xia2025superconductivity,guo2025superconductivity,sun2026twistangledependent}. However, the phase diagrams in the small twist angle limit are distinct: \ch{tWSe2} is dominated by a layer-hybridized Mott insulator at integer filling~\cite{wang2020correlated,xia2025superconductivity,guo2025angle}, whereas \ch{tMoTe2} realizes integer (IQAH) and fractional (FQAH) quantum anomalous Hall states at certain band fillings~\cite{cai2023signatures,zeng2023thermodynamic,park2023observation,xu2023observation,anderson2023programming,li2025universal,park2026van}. From a theoretical viewpoint, the low-energy theory of both materials bears several similarities: The topmost moir\'e valence bands are spin-valley locked and feature non-trivial quantum geometry with opposite spin-valley sectors carrying opposite Chern numbers~\cite{wu2019topological, devakul2021magic}, while permitting a twist-angle transferable lattice representation~\cite{crepel2024bridging}. This minimal lattice representation comprises a triangular lattice site centered at the MM stacking regions of the moiré unit cell coupled to a honeycomb lattice at the MX/XM stacking regions with spin-dependent, complex next-nearest neighbor hoppings of Haldane type. First principles simulations for \ch{tMoTe2} indicate that doped holes primarily occupy the MX/XM (honeycomb) sites, realizing a generalized Kane-Mele model. At sufficiently strong coupling, electron-electron interactions spontaneously break valley $U_\nu(1)$ and time-reversal symmetry such that doped holes occupy a single moiré Chern band only. This behavior has been reported experimentally for devices at twist angles $2.1^\circ \lesssim \theta \lesssim 4.6^\circ$~\cite{anderson2023programming,cai2023signatures,li2025universal, sun2026twistangledependent} in \ch{tMoTe2}. More recently, a reentrant IQAH state and superconductivity (SC) have also been observed at partial band filling~\cite{xu2025signatures}, prompting a flurry of theoretical works~\cite{xu2025chiral, chen2026finitemomentum, zou2026kohnluttinger, mishra2026chargeordered,gallegos2026repulsiondriven, wang2025chiral, pichler2026attraction,shi2025doping, pichler2026microscopic, lotric2026fractional}. The reentrant IQAH state has been attributed to an underlying anomalous Hall crystal (AHC)---a spontaneously formed crystal with a quantized Hall conductance~\cite{tesanovic1989hall, mishra2026chargeordered, huang2025apparent}---while the superconductor is expected to be chiral and, potentially, topological~\cite{xu2025chiral, maymann2025how, christos2025finitemomentum, sedov2026probing}. Moreover, the SC and quantum Hall states all appear in close proximity to each other in the experimental phase diagram. This suggests that these distinct phenomena may actually share a common origin in \ch{tMoTe2}. 

\begin{figure}
  \centering
  \includegraphics{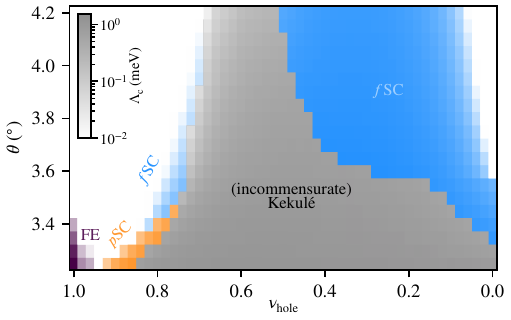}
  \caption{FRG phase diagram of spin-valley-polarized \ch{tMoTe2} as a function of hole filling $\nu_\mathrm{hole}$ and twist angle $\theta$. The central gray region corresponds to (in general incommensurate) bond order with Kekul\'e character, flanked by a large $f$-wave superconducting ($f$SC) region on the right (small $\nu_\mathrm{hole}$, blue) and an $f$SC pocket adjacent to a $p$-wave superconducting ($p$SC, orange) pocket on the left (large $\nu_\mathrm{hole}$). Close to the band edge at $\nu_\mathrm{hole} \lesssim 1$, the Fermi pocket at $\gamma$ promotes a layer-polarization, ferroelectric instability (FE, purple).}
  \label{fig:PhaseDiagram}
\end{figure}

In this work, we analyze the ordering tendencies in \ch{tMoTe2} within the spin-valley polarized phase using the functional renormalization group (FRG)~\cite{metzner2012functional,platt2013functional,dupuis2021nonperturbative,klebl2023competition,fischer2025theory,fischer2024spin,klebl2026extended}. Starting from \emph{ab initio}-based continuum models~\cite{qiu2023interactiondriven,crepel2024bridging,jia2024moire,zhang2025twistangle,fischer2025theory,ryee2026sitepolarized} we construct a twist-angle transferable Wannier model comprising the honeycomb lattice at the MX/XM stacking regions that faithfully captures the kinetics and quantum geometry of the topmost two moiré valence bands of a single valley. Projecting the dual-gated Coulomb interaction onto this Wannier basis, we track the leading instabilities as a function of twist angle and hole filling across the first moir\'e band ($0\leq\nu_\mathrm{hole}\leq1$). Our phase diagram shows a broad region of bond order with moir\'e Kekul\'e character~\cite{beck2026kekule} (incommensurate Kekul\'e), flanked by two superconducting regions (\cref{fig:PhaseDiagram}). At $\nu_\mathrm{hole}=2/3$, Hartree--Fock (HF) calculations yield a commensurate Kekul\'e-Y anomalous Hall crystal, a candidate explanation for the nearby reentrant Hall response~\cite{xu2025signatures}. In the large-hole-filling superconducting region near $\nu_\mathrm{hole}\sim0.8$, chiral $p$- and $f$-wave instabilities compete. This region corresponds qualitatively to the superconducting phase observed in experiment~\cite{xu2025signatures}.

Our FRG analysis allows us to conclude that the exchange component of the electronic interaction is responsible for stabilizing both the AHC and the superconducting states. This follows from two observations. First, translation-symmetry-breaking order in the AHC is, predominantly, a bond distortion, and therefore arises from the exchange component of the interaction. Second, the FRG channel associated with superconductivity is \emph{seeded} by particle-hole bond fluctuations. Exchange is therefore necessary for both the AHC and the superconducting states.

\begin{figure}
  \centering
  \includegraphics{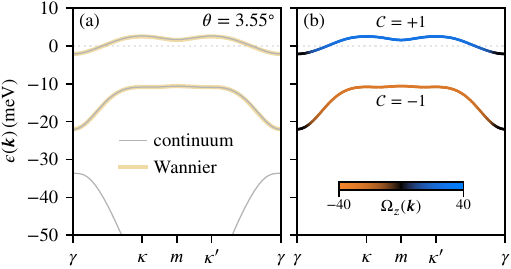}
  \caption{Continuum and Wannier model of \ch{tMoTe2} at twist angle $\theta=3.55^\circ$ in a single spin-valley sector. The two Wannier bands~(a, yellow) perfectly reproduce the top two continuum bands (gray). Their Berry curvature along the moir\'e Brillouin zone's irreducible path is shown in panel~(b), with the top (bottom) band having Chern number $\mathcal C=+1$ ($\mathcal C=-1$).}
  \label{fig:overbands}
\end{figure}

\prlparagraph{Model and method}%
Anomalous Hall transport, magnetic circular dichroism, and local magnetometry indicate spontaneous spin-valley polarization in \ch{tMoTe2} over a broad range of twist angles $\theta$ and hole fillings $\nu_{\mathrm{hole}}\leq 1$~\cite{anderson2023programming, cai2023signatures, zeng2023thermodynamic, park2023observation,xu2023observation, li2025universal, sun2026twistangledependent}.  In this work we are interested in the correlated phases that arise from this polarized normal state. We restrict the FRG analysis to the $K$ valley throughout the entire range of hole fillings $0\leq\nu_{\mathrm{hole}}\leq 1$, assuming the $K'$ bands are well separated in energy. Spin-valley locking fixes the spin within the retained valley, so we suppress the spin label in the following.

Starting from an \emph{ab initio}-based continuum description~\cite{wu2019topological, wang2024fractional, jia2024moire, zhang2025twistangle}, we construct exponentially localized Wannier functions for the two highest $K$-valley moir\'e valence bands~\footnote{Partial FRG cuts for an alternative continuum parametrization gave qualitatively compatible kinetic and instability results.}, whose opposite Chern numbers $\pm 1$ sum to zero~\cite{wu2019topological, devakul2021magic, qiu2023interactiondriven, crepel2024bridging, fischer2025theory, ryee2026sitepolarized}. The Wannier orbitals are centered at the XM and MX stacking regions and have dominant weight on opposite layers, forming an emergent honeycomb lattice (see \cref{app:continuum-wannier,app:wannier-interactions}).
Projecting the continuum Hamiltonian onto the Wannier basis yields a tight-binding model that reproduces the dispersion and Chern numbers of both continuum bands (\cref{fig:overbands}). Its dominant terms are nearest-neighbor and complex next-nearest-neighbor hoppings, giving it a Haldane-model-like structure~\cite{haldane1988model}. When increasing the hole filling $\nu_\mathrm{hole}$ in our model, the Fermi surface undergoes a Lifshitz transition from two pockets centered at $\kappa$ and $\kappa'$ near $\nu_\mathrm{hole}=0$ to a single pocket centered at $\gamma$ near $\nu_\mathrm{hole}=1$. Valley polarization breaks time reversal $\mathcal T$, while the tight-binding model retains the symmetries $C_{3z}$ and $C_{2y}\mathcal T$, with $C_{2y}$ exchanging the layers (and the two honeycomb sublattices).

Interactions are included via a realistic dual-gate-screened Coulomb potential with a short-ranged Ohno regularization~\cite{ohno1964some, throckmorton2012fermions, fischer2024supercell, fischer2025theory},
\begin{equation}
    V(r) = 4V_0\sum_{k=0}^\infty K_0\left[ (2k+1)\pi\,\frac{\sqrt{r^2+a^2}}{\xi} \right] \,.
    \label{eq:Vq}
\end{equation}
Here, $K_0$ is the zeroth-order modified Bessel function of the second kind, and $\xi=5\,\mathrm{nm}$ is the gate-to-gate separation. We set
$V_0=\alpha/(\epsilon\xi)$ and $a=\alpha/(\epsilon U)$, with
the dielectric constant of the sample's environment $\epsilon=16$. We choose the short-distance interaction scale $U=3\,\mathrm{eV}$ motivated by cRPA values of the Hubbard interaction in monolayer \ch{MoTe2}.
Projected onto the Wannier basis, the interaction takes the form
\begin{equation}
    H_{\mathrm{int}} = \sum_{\bm R \bm r \bm R' \bm r'} V_{(\bm R,\bm R+\bm r),(\bm R',\bm R'+\bm r')}\, c^\dagger_{\bm R\vphantom{'}} c^{\vphantom{\dagger}}_{\bm R\vphantom{'}+\bm r} c^\dagger_{\bm R'} c^{\vphantom{\dagger}}_{\bm R'+\bm r'} \,,
    \label{eq:HI}
\end{equation}
where $c^\dagger_{\bm R}$ creates a spin-valley polarized fermion in the Wannier orbital centered at honeycomb site $\bm R$. 
The matrix elements $V_{(\bm R,\bm R+\bm r),(\bm R',\bm R'+\bm r')}$ couple bilinears centered at $\bm R+\bm r/2$ and $\bm R'+\bm r'/2$ and decay exponentially with the bond lengths $|\bm r|$ and $|\bm r'|$ owing to the localization of the Wannier functions. The density-density elements ($\bm r=\bm r'=0$) are well approximated by the screened potential in \cref{eq:Vq} evaluated at $|\bm R-\bm R'|$. For details see \cref{app:wannier-interactions}.

We investigate correlation-driven instabilities of the normal state with the functional renormalization group (FRG)~\cite{metzner2012functional, platt2013functional, dupuis2021nonperturbative}. FRG is based on introducing an infrared cutoff $\Lambda$ in the bare propagator and lowering it from the ultraviolet towards zero. During the flow, high-energy modes are integrated out, and their effect is encoded in a scale-dependent effective interaction. Rapid growth of the two-particle vertex $\Gamma^{(4)}$ signals an instability at a scale $\Lambda_c$. The channel, momentum dependence, and orbital structure of the leading mode identify the corresponding order.
We apply two standard approximations to the FRG flow equations for the scale-dependent one-particle-irreducible vertex functions: We (i) truncate the hierarchy of flow equations at the two-particle vertex $V^\Lambda\equiv\Gamma^{(4)}$ and (ii) neglect its frequency dependence~\cite{metzner2012functional, platt2013functional}. Furthermore, we work at zero temperature with a sharp frequency cutoff, $G^\Lambda(i\omega)=\Theta(|\omega|-\Lambda)G_0(i\omega)$, and use the truncated-unity (TU) compression scheme to analyze the multi-orbital Wannier model~\cite{husemann2009efficient, lichtenstein2017highperformance, beyer2022reference, profe2022tu}. The critical scale $\Lambda_c$ characterizes the energy scale of the leading instability and serves as a rough proxy for its transition temperature.
The full vertex $V^\Lambda$ feeds the particle-particle ($\mathcal P$), crossed particle-hole ($\mathcal C$), and direct particle-hole ($\mathcal D$) channels, allowing mutual feedback between pairing and particle-hole fluctuations. In the spin-valley polarized model, fermionic antisymmetry relates $\mathcal C$ and $\mathcal D$ by crossing,
which the FRG preserves when initialized with both the direct and the exchange contribution of \cref{eq:HI}.

\prlparagraph{Phase diagram}%
\Cref{fig:PhaseDiagram} shows the FRG phase diagram obtained with the full Coulomb interaction projected onto the Wannier basis, as a function of twist angle $\theta$ and hole filling $\nu_\mathrm{hole}$ at zero displacement field. Color identifies the leading instability, while its intensity indicates the corresponding critical scale $\Lambda_c$.
The phase diagram reveals two disconnected superconducting regions. In the large-hole-filling region near $\nu_\mathrm{hole}\sim0.8$, $p$-wave and $f$-wave pairing states, denoted by $p$SC and $f$SC, closely compete.
A second $f$SC region occurs at small hole fillings. A broad region of translation-symmetry-breaking (incommensurate) Kekul\'e order separates the two superconducting regimes at intermediate hole fillings (gray region in \cref{fig:PhaseDiagram}).
The proximity of the Kekul\'e and superconducting regions suggests a common microscopic mechanism. As shown below, exchange-driven bond fluctuations both promote (incommensurate) Kekul\'e order and generate an effective attraction in the Cooper channel.
At a representative commensurate filling $\nu_\mathrm{hole} = 2/3$, HF calculations identify a gapped AHC with Kekul\'e-Y bond order and a total Chern number $\mathcal C=1$ for the occupied hole bands. Near $\nu_\mathrm{hole}=1$, the small Fermi pocket around $\gamma$ restricts low-energy scattering to small momentum transfers, favoring the $\bm q=\gamma$ channel. In this regime, FRG finds a dominant ferroelectric (FE) instability characterized by layer polarization and broken $C_{2y}\mathcal{T}$ symmetry.

At $\nu_\mathrm{hole}=1$, our spin-valley-polarized model supports an IQAH state with Chern number $\mathcal C=1$, consistent with experimental observation~\cite{xu2025signatures}. The nearby ferroelectric order at $\nu_\mathrm{hole} \lesssim 1$ enters the effective two-orbital model as a layer-staggered Semenoff-like mass. 
Our Hartree--Fock calculations (\cref{fig:lphf}) support the persistence of the IQAH state in the presence of this layer polarization.
At smaller fillings, the superconducting region near $\nu_\mathrm{hole}\sim0.8$ corresponds qualitatively to an experimental SC phase observed at $\nu_\mathrm{hole}=0.71$--$0.76$~\cite{xu2025signatures}.
We associate the broad moir\'e bond order region with the insulating regime observed at low hole fillings and propose its commensurate AHC at $\nu_\mathrm{hole}=2/3$ as a microscopic counterpart to the reentrant IQAH state observed at nearby fillings~\cite{xu2025signatures}. The same bond order tendency thus connects the insulating and reentrant Hall regimes, while the corresponding bond fluctuations also generate attraction in the Cooper channel, providing a microscopic connection to the superconducting instability.
Our results qualitatively reproduce the IQAH--SC--insulator sequence and the appearance of reentrant integer Hall behavior at partial filling. The experimental FCI states near $\nu_\mathrm{hole}=0.6$--$0.7$ lie beyond the scope of the present FRG truncation.

\begin{figure}
    \centering
    \includegraphics{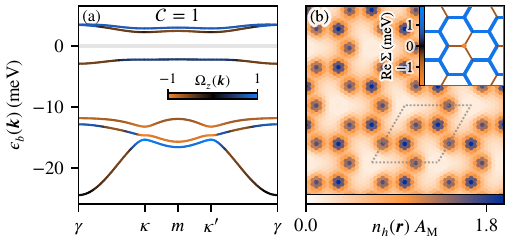}
    \caption{Hartree--Fock ground state at $\nu_\mathrm{hole}=2/3$ and $\theta=3.45^\circ$ corresponding to Kekul\'e-Y order. (a)~Reconstructed band structure in the $\rthree\times\rthree$ unit cell, with the top two bands' Berry curvature summing to $\mathcal C=1$, rendering the state an anomalous Hall crystal. (b)~Real-space pattern of the occupied hole density $n_h(\bm r)$ with clear Y-pattern. The dashed lines indicate the $\rthree\times\rthree$ moir\'e supercell. The inset in~(b) displays (the real part of) the Hartree--Fock self-energy in the Wannier basis, clearly revealing its Kekul\'e-Y bond pattern.}
    \label{fig:kekule-hf}
\end{figure}

\prlparagraph{Anomalous Hall crystal}%
The leading FRG instability in the (incommensurate) Kekul\'e region has most of its weight in the bond sector, with negligible residual on the local-density components. Its transfer momentum lies on the $\gamma$--$\kappa$ line, mostly close to $\bm q=\kappa$ (see \cref{fig:qvec}).
To characterize the resulting ordered state, we perform self-consistent HF calculations using a commensurate reconstruction with $\bm q=\kappa$. This reconstruction breaks the discrete translation symmetry of the moir\'e lattice, forming a $\rthree\times\rthree$ supercell.
At $\nu_{\rm hole}=2/3$, the HF solution exhibits a Kekul\'e-Y bond pattern as expected from the leading FRG instability. This state also breaks sublattice/layer symmetry, accompanied by an on-site density modulation. The real-space charge distribution is shown in \cref{fig:kekule-hf}(b). The reconstructed quasiparticle spectrum, see \cref{fig:kekule-hf}(a), is gapped, and the two occupied hole bands have a total Chern number $\mathcal C=1$, resulting in a quantized Hall response. We identify this state as an anomalous Hall crystal.

At $\nu_{\rm hole}=1/3$, the preferred HF solution instead exhibits Kekul\'e-O order and is topologically trivial, with $\mathcal C=0$ (see \cref{fig:hf13}). A Kekul\'e-Y solution can also be stabilized at this filling but has a higher free energy, which is expected from the leading FRG instability having Kekul\'e-O character at small filling.
Thus, although bond order occurs over a broad filling range, its real-space structure and topology depend on filling---the normal state is already topological. The bond character of the incommensurate Kekul\'e instability motivates our analysis below of how exchange-driven particle-hole fluctuations contribute to pairing in the neighboring superconducting region.

\begin{figure}
    \centering
    \includegraphics{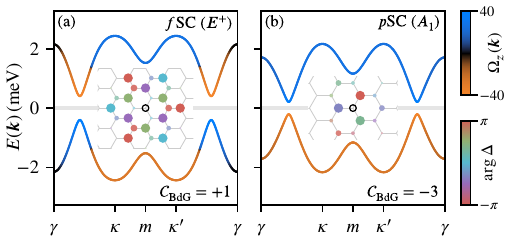}
    \caption{Bogoliubov-de Gennes (BdG) quasiparticle band structures of the two superconducting states at $\nu_\mathrm{hole}=0.76$. (a)~Chiral $f$SC in the $E^+$ irreducible representation ($\theta=3.55^\circ$) with most of its weight on equal-sublattice bonds (see inset) that leads to $\mathcal C_\mathrm{BdG}=+1$. The Berry curvature distribution is largely equivalent to the normal state [cf.~\cref{fig:overbands}(b)].
    (b)~Chiral $p$SC in the $A_1$ irreducible representation ($\theta=3.45^\circ$), which instead has its dominant weight on inter-sublattice bonds. Its Berry curvature around $\bm k=\gamma$ is inverted with respect to the normal state, resulting in a Chern number $\mathcal C_\mathrm{BdG}=-3$. For both superconducting states, the inset shows amplitudes/phases of the gap centered around sublattice A. The sublattice B counterpart can be obtained from $C_{2y}\mathcal T$ symmetry through $\Delta_{AA}(\bm r) = -\Delta_{BB}(-\bm r)$.}
    \label{fig:BdGBerry}
\end{figure}

\prlparagraph{Superconductivity}%
Bordering the incommensurate Kekul\'e region,
we observe two superconducting regions. We classify the superconductors according to their real-space structure, chiral $p$-wave ($p$SC) and chiral $f$-wave ($f$SC).
Due to the Wannier orbitals' $p^+$ character, these harmonic labels correspond to non-intuitive irreducible representations of the moir\'e-scale $C_{3z}$ symmetry: $A_1$ ($p$SC) and $E^+$ ($f$SC).
At small hole filling, pairing connects the Fermi pockets at $\kappa$ and $\kappa'$, a geometry that can support a full $f$-wave gap with or without chirality. Near $\nu_\mathrm{hole}\sim 0.8$, $p$SC and $f$SC compete as pairing instabilities of a single Fermi pocket around $\gamma$.

To gain insight into the superconductors' properties, we perform a Bogoliubov-de Gennes (BdG) mean field analysis using the gap functions obtained from the FRG flow.
\Cref{fig:BdGBerry} presents the quasiparticle band structures and the real-space patterns of the superconducting order parameters as insets.
The chiral $f$SC state, cf.~\cref{fig:BdGBerry}(a), has most of its weight on same-sublattice neighbors at bond distances of one and two moir\'e lattice constants.
Its occupied (particle-like) BdG quasiparticle bands result in a BdG Chern number $\mathcal C_\mathrm{BdG}=+1$, with the Berry curvature only slightly redistributed when compared to the normal state bands, see \cref{fig:overbands}(b).
The chiral $p$SC state in \cref{fig:BdGBerry}(b), on the other hand, is dominated by nearest-neighbor inter-sublattice pairing.
Berry curvature around $\bm k=\gamma$ is redistributed, which results in a superconducting state with $\mathcal C_\mathrm{BdG}=-3$.

\begin{figure}
    \centering
    \includegraphics{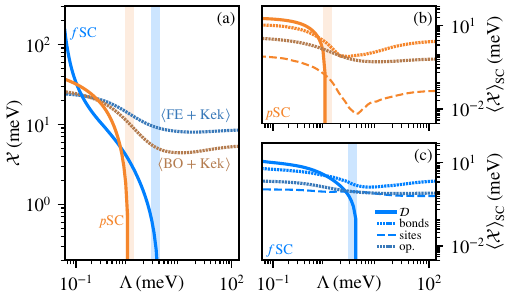}
    \caption{ Pairing mechanism in \ch{tMoTe2}. Panel~(a) shows the projected pairing interaction $\mathcal X_x(\Lambda)=-\langle x|\mathbb P[V^\Lambda]|x\rangle$ along the RG flow at $\theta=3.55^\circ$ and $\nu_\mathrm{hole}=0.76$. Here $|x\rangle$ is the fixed $f$SC (blue) or $p$SC (orange) pairing eigenvector obtained at $\Lambda_c$. Positive $\mathcal X$ indicates attraction, and the shaded regions mark the onset of attraction in the respective pairing channels.
    Panels~(b,c) show how the attraction is generated along the flow:
    We plot those parts of the particle-hole vertex that are attractive in the particle-hole channel \emph{and} attractive in the respective superconducting channel (glue modes);
    split into bond- (dotted) and site-specific (dashed) fluctuations.
    For reference, we also show the respective onset region (shading) and the net particle-hole contribution to the pairing interaction in state $x$, plotted with positive values indicating attraction.
    The dimmed dotted lines (op.) refer to the glue (b,c) and expectation value (a) of local fluctuation operators constructed from the strongest glue modes.
    For either $p$SC~(b, orange) or $f$SC~(c, blue), this operator consists of incommensurate Kekul\'e fluctuation channels mixed with bond order ($p$SC) and FE ($f$SC) at $\bm q=0$, respectively; see \cref{sec:bo-fe-kek}.
    }
    \label{fig:glue}
\end{figure}

\prlparagraph{Pairing mechanism}%
The proximity of the (incommensurate) Kekul\'e order and the large-hole-filling superconducting region in
\cref{fig:PhaseDiagram} suggests a common fluctuation mechanism. By resolving the particle-hole contributions to pairing along the FRG flow, we show that exchange-driven bond fluctuations both give rise to the Kekul\'e instability and generate the dominant Cooper-channel attraction for the two competing superconducting states. To see how the pairing attraction develops, we analyze the effective interaction $V^\Lambda$ along the RG flow, i.e., from its bare value at $\Lambda=\infty$ down to the critical scale $\Lambda_c$.
\Cref{fig:glue}(a) shows $V^\Lambda$ projected onto the $p$SC (orange) and $f$SC (blue) states as a function of $\Lambda$ at $\theta=3.55^\circ$ and $\nu_\mathrm{hole}=0.76$. We use the leading ($f$SC) and subleading ($p$SC) eigenvectors of the particle-particle vertex at the critical scale $\Lambda_c$ and hold them fixed throughout the projection. Both projected interactions are initially repulsive and become attractive at intermediate $\Lambda$ (shaded regions). Because $p$SC pairs predominantly on nearest-neighbor bonds, it must overcome a larger bare repulsion and becomes attractive later in the flow than $f$SC [\cref{fig:glue}(a)].
At smaller twist angles, where the effective interaction is stronger, $p$SC prevails, consistent with a stronger renormalization of the nearest-neighbor pairing interaction. At larger angles, $f$SC leads (\cref{fig:PhaseDiagram}). At the chosen $\theta=3.55^\circ$, the $f$SC interaction grows most strongly and sets the critical scale. To identify the fluctuations that \emph{seed} this attraction, we resolve the particle-hole contributions to each pairing channel.

For each superconducting state $x$, we construct the zero-momentum Cooper projector $P_x(\bm q_P)=\ketbra{x}{x}\delta_{\bm q_P,0}$ and express it in the particle-hole channel as $P_x^D=\mathbb D[\mathbb P^{-1}[P_x]]$ using the TU channel projections~\footnote{%
This ``projection''{} operation is standard for the truncated unity FRG formulation, see, e.g., Ref.~\cite{profe2022tu} and references therein. As the TU basis is truncated, an operator in channel $\mathcal X$ rewritten into channel $\mathcal Y$ (through the linear operation $\mathbb Y[\mathbb X^{-1}[\cdot]]$) truncates those parts that are representable exclusively in channel-$\mathcal X$. Conversely, though, a state can only be seeded by those parts of the channel $\mathcal X$ representable in channel $\mathcal Y$.
}. We label the four-point vertex by the scattering process $(\bm k_1,\bm k_2)\to(\bm k_3,\bm k_4)$ and the Cooper-pair momentum by $\bm q_P=\bm k_1+\bm k_2$. In \cref{fig:glue}(b,c), we restrict the particle-hole vertex $V^D(\bm q)$ to a subspace of fluctuations using the operator $O(\bm q)$ and evaluate its contribution to pairing in state $x$,
\begin{equation}
    \mathcal D_x[O] =
    \Tr\big(P_x^D(\bm q)\,O(\bm q)\,V^D(\bm q)\,O(\bm q)\big),
    \label{eq:fulltrace}
\end{equation}
where the trace runs over fermionic bilinear indices and particle-hole transfer momenta $\bm q=\bm k_1-\bm k_3$. Setting $O=\mathbb 1$ returns the net attraction that the particle-hole channel generates for the state $x$, and serves as the baseline for the ``glue''{}, shown as solid lines ($\mathcal{D}$) in \cref{fig:glue}(b,c).
At each $\bm q$, we diagonalize $V^D(\bm q)$ to obtain the eigenmodes $u_n(\bm q)$ and eigenvalues $e_n(\bm q)$. We construct an attraction projector $O=P_-(\bm q)$ from modes $u_n$ that are attractive in the particle-hole channel ($e_n<0$)
and contribute attraction to state $x$ ($e_n\braket{u_n|P_x^D|u_n}<0$). We impose $e_n<0$ to isolate modes that can be amplified by particle-hole fluctuations. The second criterion selects those modes that also contribute attraction in the Cooper channel. We decompose each selected mode's contribution to pairing into site and bond components by weighting it with $\braket{u_n|P_s|u_n}$ and $\braket{u_n|P_b|u_n}$, respectively, where $P_s$ and $P_b$ project onto on-site and bond form factors. Summed over the selected modes and transfer momenta, the site and bond contributions add up to $\mathcal D_x[P_-]$ and appear as dashed (site) and dotted (bond) curves in~\cref{fig:glue}(b,c).

Strikingly, the analysis reveals that both the $p$SC~(b) and the $f$SC~(c) states are predominantly driven by bond fluctuations, and that site fluctuations play a minor role. 
The dominant bare interaction is a nearest-neighbor density repulsion (i.e., in the site sector). Its exchange counterpart in the antisymmetrized vertex couples nearest-neighbor bond bilinears, providing a microscopic source for the bond fluctuations.
To resolve the momentum and form-factor structure of the fluctuations that mediate pairing, we analyze the particle-hole vertex at $\Lambda_c$ and construct a local operator $O_x$ for each pairing state $x$ that captures most of its attraction (\cref{sec:bo-fe-kek}). In real space, $O_x$ highlights the patterns of site and bond fluctuations that contribute most strongly to pairing (\cref{fig:kek-rs}). Both $p$SC and $f$SC operators have Kekul\'e character over a range of momentum transfers near $\bm q = \kappa$. At $\bm q = \gamma$, the $p$SC operator has bond character ($\mathrm{BO+Kek}$), while the $f$SC operator has ferroelectric character ($\mathrm{FE+Kek}$), with weight on the on-site layer-polarization mode $n_A-n_B$. This mode contributes attraction to the predominantly same-sublattice $f$SC state [\cref{fig:BdGBerry}(a)]. The dark dotted curves in \cref{fig:glue} show the particle-hole expectation values of these operators in~\cref{fig:glue}(a) and their contributions to pairing in~\cref{fig:glue}(b,c).

Calculating the phase diagram with a zero bond length truncation (``IOBI''{} approximation, see Refs.~\cite{honerkamp2018efficient, klebl2020functional})
eliminates the instabilities associated with particle-hole fluctuations at $\bm q\approx\kappa$, including both the bond-density wave and the neighboring superconducting instabilities (\cref{fig:pd_iobi}).
Hence the relevant bond fluctuations originate from the exchange component of the antisymmetric interaction vertex~\footnote{%
Keeping only density-density interactions yields a qualitatively similar phase diagram to the full Coulomb interaction setup, cf.~\cref{fig:phase-dd}. This means that the exchange component must be the source of the Kekul\'e order as well as the pairing glue.%
}. As these fluctuations grow along the FRG flow, they favor the incommensurate Kekul\'e instability and generate attraction in the pairing channel.

Conventional direct-channel RPA omits the bond fluctuations that drive these instabilities. Generalized RPA, formulated through an FRG flow without the particle-particle channel, retains direct and exchange contributions in the particle-hole channel over finite bond lengths and qualitatively recovers the leading pairing tendencies upon projection onto the Cooper channel (\cref{fig:cd-flow}). This comparison requires damping the particle-hole vertex, whose growth is overestimated when the particle-particle channel is omitted. By retaining the feedback between these channels, the full FRG flow shows how the exchange component of the screened Coulomb repulsion generates the attraction that seeds topological superconductivity in a spin-valley-polarized moir\'e Chern band.

\prlparagraph{Conclusion}% 
Our calculations identify exchange-driven particle-hole bond fluctuations as the microscopic origin of (incommensurate) moir\'e Kekul\'e order in twisted bilayer \ch{MoTe2}. In the neighboring superconducting region of our phase diagram, near $\nu_\mathrm{hole}\sim0.8$, the same fluctuations supply the dominant Cooper-channel attraction for topological superconductivity with competing chiral $p$- and $f$-wave pairing. At $\nu_\mathrm{hole}=2/3$, Hartree--Fock calculations yield a commensurate Kekul\'e-Y anomalous Hall crystal, a candidate explanation for the nearby reentrant Hall response. Our results predict a concrete experimental signature near $\nu_\mathrm{hole}\sim0.8$. When superconductivity develops in one of the competing chiral $p$- and $f$-wave channels, fluctuations in the other channel can form a collective excitation known as a Bardasis-Schrieffer mode. Higher-order harmonics break inversion symmetry of the continuum Hamiltonian, so the $\gamma$-centered pocket could make this mode visible in the linear optical response~\cite{levitan2026trigonal}. Exchange will also be important for the strong-coupling phases, such as the fractional Chern insulator (FCI) states: the effective interaction in the topmost band, as obtained from a constrained FRG (cFRG) treatment~\cite{honerkamp2012effective, honerkamp2018efficient}, inherits the intrinsic bond sensitivity of our FRG analysis.

\let\oldaddcontentsline\addcontentsline% Store \addcontentsline
\renewcommand{\addcontentsline}[3]{}% Make \addcontentsline a no-op
\medskip
\prlparagraph{Acknowledgements}%
We thank Zhengyan Darius Shi for detailed discussion of the strong coupling results in \ch{MoTe2}.
We thank Michael Knap, Fabian Pichler, and Mathias S. Scheurer for suggestions and useful discussion.
The work in Würzburg was funded by the Deutsche Forschungsgemeinschaft (DFG, German Research Foundation) -- Project-ID 258499086 -- SFB 1170; through the Würzburg-Dresden Cluster of Excellence on Complexity, Topology, and Dynamics in Quantum Materials (ctd.qmat) -- Project-ID 390858490 -- EXC 2147; and through the Research Unit QUAST -- Project-ID 449872909 -- FOR 5249.
SVS thanks the Hanns-Seidel-Foundation and the Three Physicist Philanthropic Trust for financial support. 
TH is supported by the US Department of Energy, Office of Basic Energy Sciences, Division of Materials Sciences and Engineering, under Contract No.~DE-AC02-76SF00515S and by the DFG under Project No. 537357978. 
AF~is funded by the Deutsche Forschungsgemeinschaft (DFG, German Research Foundation) -- 572935092. The Flatiron Institute is a division of the Simons Foundation.
The authors used Claude Opus 5.5 (Anthropic) for plotting and data curation.

\bibliography{MoTe2_references}
\let\addcontentsline\oldaddcontentsline% Restore \addcontentsline

\supplement{Supplemental Material\\\paperTitle}
\AddToHook{subsection}{\FloatBarrier}
\tableofcontents

\section{Continuum description of \texorpdfstring{\ch{MoTe2}}{}}
\label{app:continuum-wannier}
To describe the electronic structure of \ch{tMoTe2}, we start from a continuum description of the system~\cite{wu2019topological,wang2024fractional,jia2024moire,zhang2025twistangle}, which is a $\bm k\cdot\bm p$ expansion for the spin-valley locked states near the $K^{(\prime)}$ valleys of the two MoTe\textsubscript2 monolayers coupled by moir\'e potentials. Focusing on the spin sector coming from the $K$ valley of the two monolayers, the continuum Hamiltonian as a matrix in layer space reads
\begin{equation}
    H(\bm k) = \begin{pmatrix}
        - \hbar^2 (\bm k-\kappa)^2 / 2m^* + \Delta_+(\bm r) & T_M(\bm r) \\
        T_M^\dagger(\bm r) & -\hbar^2(\bm k-\kappa^\prime)^2/2m^* + \Delta_-(\bm r)
    \end{pmatrix},
    \label{eq:continuum}
\end{equation}
with $\hbar^2/2m_e = 3810\,\mathrm{meV}\,\text{\AA}^2$ and $m^* = 0.60\,m_e$ given relative to the bare electron mass. The $\kappa$ and $\kappa^\prime$ points denote the position of the $K$-point coming from the top and bottom layers, respectively. The intra- and inter-layer moir\'e couplings read~\cite{wu2019topological}
\begin{align}
    \Delta_{\pm}(\bm r) &{}= 2V \sum_{\bm g \in \, \myhexagon{3pt}}  \cos(\bm g\cdot \bm r \pm \psi) \,, \\
    T_M(\bm r) &{}= w\,\big( 1 + e^{i\bm g_1\cdot\bm r} + e^{i\bm g_2\cdot\bm r} \big) \,.
\end{align}
The parameters $V=20.8\,\mathrm{meV}$, $\psi = 107.7^\circ$, and $w=-23.8\,\mathrm{meV}$ were obtained in Ref.~\cite{wang2024fractional} by fitting \cref{eq:continuum} to large-scale \emph{ab initio} calculations at the commensurate twist angle $\theta = 3.89^\circ$. The `\myhexagon{4pt}'{} denotes one $C_3$-orbit of moir\'e reciprocal lattice vectors, and $\bm g_{1,2}$ are two reciprocal lattice vectors in the first shell rotated by $60^\circ$ with respect to each other. We diagonalize \cref{eq:continuum} in a plane-wave basis $\ket{\bm G, l}$, where $\bm G$ runs over the moir\'e reciprocal lattice up to the third shell, and denote the resulting eigenvectors by $U_{\bm G l, b}(\bm k)$ with band index $b$.

\section{Effective Wannier model and projected interactions}
\label{app:wannier-interactions}
To describe correlated states at partial filling of the moiré flat bands of \ch{MoTe2}, we construct a minimal Wannier model and project the dual-gated Coulomb interactions \cref{eq:Vq} onto them. The Wannierization follows the single-shot Löwdin procedure described extensively in Refs.~\cite{fischer2025theory,guo2025angle}. Optimal subspace disentanglement across twist angles is achieved by introducing a weighting function $w_{\bm k b} = \exp\!\big[\min(\varepsilon_b(\bm k), 0)/\sigma_w\big]$ into the overlap matrix $A_{bs}(\bm k) = w_{\bm k b}\langle U_{b}(\bm k) | g_{s}(\bm k) \rangle$ with $\varepsilon_b(\bm k) = E_b(\bm k) - \min_{\bm k'} E_1(\bm k')$ the continuum band energy measured from the bottom of the topmost moiré band $E_1$ and $\sigma_w = 20\,$meV. This way, bands overlapping in energy with the topmost band enter with full weight while deeper bands are suppressed exponentially. The trial functions $g_{s}(\bm k)$, $s\in\{A,B\}$, are two $p^+$ orbitals at the Wyckoff positions $2_{\mathrm{b}}$ (the XM and MX stacking regions), which form the two sublattices of the emergent honeycomb lattice.  As shown in \cref{fig:overbands}, the Wannier orbitals describe the topmost two moiré bands in each valley and form an effective Haldane model. To faithfully model the role of the dual-gated Coulomb interaction, we project the kernel defined in \cref{eq:Vq} onto the Wannier basis. We denote the real-space Wannier function of the orbital centered at honeycomb site $\bm R$ by $\mathcal W_{\bm R}(\bm \rho)$, where all Wannier functions on the same sublattice are related by moir\'e lattice translations. The matrix elements of the interaction in \cref{eq:HI} then read
\begin{equation}
    V_{(\bm R,\bm R+\bm r),(\bm R',\bm R'+\bm r')} =
    \sum_{\bm\rho,\bm\rho'}
    \mathcal W^*_{\bm R}(\bm\rho)\,
    \mathcal W^{\vphantom{*}}_{\bm R+\bm r}(\bm\rho)\,
    V(|\bm\rho-\bm\rho'|)\,
    \mathcal W^*_{\bm R'}(\bm\rho')\,
    \mathcal W^{\vphantom{*}}_{\bm R'+\bm r'}(\bm\rho') \,,
\label{eq:general_interaction_projection}
\end{equation}
with the sums over $\bm\rho$ and $\bm\rho'$ running over all real-space positions, i.e., moir\'e unit cells, intra-cell positions, and both layers. Since we consider a single spin-valley sector, the Pauli exclusion principle forbids any terms with two identical creation or annihilation operators, e.g., an on-site repulsion.

Instead of computing the full interaction tensor, the exponential localization of the Wannier orbitals in conjunction with the density-density structure of the bare Coulomb interaction motivates truncating it in real space. In the parametrization of \cref{eq:HI}, the elements with nonzero bond lengths $|\bm r|$ or $|\bm r'|$ describe exchange, pair hopping, and other three- and four-center terms (counting the distinct Wannier centers among $\bm R$, $\bm R+\bm r$, $\bm R'$, and $\bm R'+\bm r'$), which decay exponentially with $|\bm r|$ and $|\bm r'|$.
To gain physical insight into the system, we further compare different
approximations to the projected interaction in the Wannier basis, namely (i)
keeping only density-density interactions, $\bm r = \bm r' = 0$, and (ii)
keeping all projected interaction terms within a cutoff radius of $|\bm R'-\bm
R| \le 2.05 \, a_M$ according to \cref{eq:HI}. The latter represents a full unitary transformation of the Hilbert space associated with the two uppermost moiré bands of \ch{tMoTe2}. For example, at $\theta=3.8^\circ$ the largest discarded interaction matrix elements that are not Pauli forbidden are on the order of $0.03\,\mathrm{meV}$ (vs.~$12\,\mathrm{meV}$ nearest-neighbor repulsion) and describe assisted intra- and inter-site hopping.

\section{Additional Hartree--Fock Data}
\begin{SCfigure}
    \centering
    \includegraphics{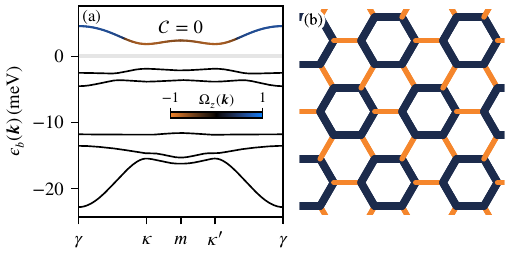}
    \caption{Self-consistent HF solution at $\nu_{\mathrm{hole}} = 1/3$ for $\theta = 3.45^\circ$ in a commensurate $\rthree\times\rthree$ supercell. Panel~(a) shows the quasiparticle band structure with a clear gap at $\nu_\mathrm{hole} = 1/3$. The Chern number of the occupied hole sector is $\mathcal C=0$. Panel~(b) displays the real-space pattern of the self-energy. The Kekul\'e-O pattern is clearly visible; most of the self-energy's weight is on the bonds with only a marginal on-site modulation.}
    \label{fig:hf13}
\end{SCfigure}

\Cref{fig:hf13} presents Hartree--Fock results for $\nu_\mathrm{hole}=1/3$ and $\theta=3.45^\circ$, where the system's ground state is the Kekul\'e-O state. This state is symmetry-inequivalent to the Kekul\'e-Y state at $\nu_\mathrm{hole}=2/3$, which can also be stabilized at $\nu_\mathrm{hole}=1/3$, but at higher free energy.
For all Hartree--Fock (HF) runs, we used a $30\times30$ momentum grid, $T=0.01\,\mathrm{meV}$, linear mixing with mixing factor $0.5$, and a convergence threshold of $10^{-6}$ in the self-energy.

\begin{SCfigure}
    \centering
    \includegraphics{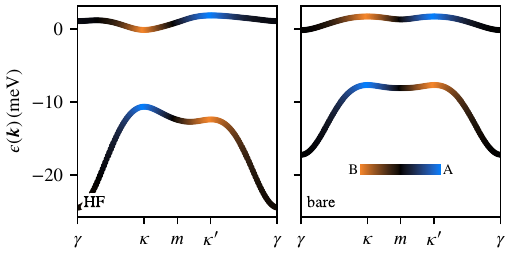}
    \caption{Hartree--Fock band structure (left) at $\nu_\mathrm{hole}=0.98$ and $\theta=3.25^\circ$~(a). The layer-polarized FE state predicted by FRG (see \cref{fig:PhaseDiagram}) is clearly realized, with the orbital polarization strongly asymmetric when compared to the normal state band structure (right). As the Hartree--Fock solution can be adiabatically connected to the normal state, the system's topology remains unchanged.}
    \label{fig:lphf}
\end{SCfigure}

The layer-polarized state at $\nu_\mathrm{hole}\approx1$ (\cref{fig:lphf}) is
obtained from translation-invariant HF in the primitive (two-orbital) cell.
At $\theta=3.25^\circ$ and $\nu_\mathrm{hole}=0.98$, we compared two seeds: a small layer polarization of $\pm1\,\mathrm{meV}$ and an unpolarized seed.
The Wannier orbitals are layer polarized by $\geq 94\%$, so layer polarization is orbital polarization.
The polarized seed converges to a layer-polarized state with orbital densities $0.457$ and $0.563$, i.e., $n_A-n_B=-0.107$.
The unpolarized seed stays symmetric.
The layer-polarized state is lower in energy, by $15\,\mu\mathrm{eV}$ per moir\'e cell ($E_\mathrm{HF}=-2.0053$ vs.\ $-1.9907\,\mathrm{meV}$).
Both states are gapped ($10.5$ vs.\ $12.3\,\mathrm{meV}$) and have the same occupied Chern number as the normal state, consistent with an FE state that is adiabatically connected to it.
The polarization is in the direction of the FE instability found by FRG in this region of \cref{fig:PhaseDiagram}.

\section{FRG Details}
\label{app:frg-details}
We employ the divERGe library~\cite{profe2024diverge, profe2024codebase} to perform truncated-unity FRG (TUFRG)~\cite{husemann2009efficient, lichtenstein2017highperformance, profe2022tu} simulations for the spinless (spin-valley polarized) two-orbital Wannier model.
The FRG runs include all three channels $\mathcal P$, $\mathcal C$, $\mathcal D$ with full interchannel feedback, which preserves fermionic antisymmetry.
We use the standard approximations of a static vertex, $T=0$, and a sharp Matsubara frequency cutoff $\Lambda$.
The bosonic (fermionic) momentum grids are resolved on $48\times48$ ($720\times720$) regularly spaced points in the primitive reciprocal zone.
Secondary momenta of interactions are truncated with form factors, where all bonds up to $|\bm b|\le 2.05\,a_M$ are included (this is the truncated unity approximation).
The non-density-density elements of the projected Coulomb tensor (\cref{app:wannier-interactions}, same truncation range as the TU approximation) enter as $\mathcal D$-channel form-factor vertices.

The FRG flow equation is integrated with divERGe's explicit Euler integrator in $\Lambda$, starting at $\Lambda = V_\mathrm{max} = 30\,W_1$ ($W_1$ denotes the width of the topmost band, \emph{not} the two-band width $W$ of the main text).
We choose the step size as $|d\Lambda| = \min(0.1\,\Lambda,\; 0.5\,W_1\,\Lambda/V_\mathrm{lead})$ with $V_\mathrm{lead}$ the current largest eigenvalue of $V^P$ or $V^D$, bounded below by $5\times10^{-5}\,W_1$.
As stopping criterion, we use the largest eigenvalue of $V^P$ or $V^D$ (the full vertex projected with $\mathbb P$ or $\mathbb D$): the flow stops when it exceeds $V_\mathrm{max}=30\,W_1$.
The stopping criterion directly defines $\Lambda_c$ and the leading channel.
Runs reaching $\Lambda_\mathrm{min}=5\times10^{-4}\,W_1$ without hitting the stopping criterion are classified as metallic (no instability).

\begin{SCfigure}
    \centering
    \includegraphics{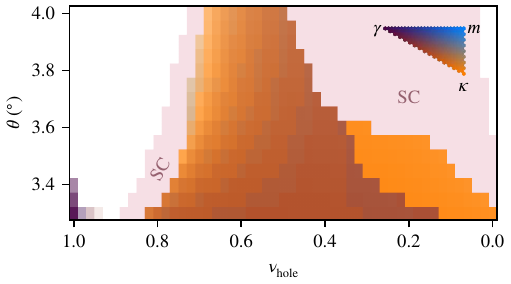}
    \caption{FRG phase diagram as a function of twist angle and filling, with the color
    encoding the leading momentum transfer $\bm q$ of the charge-channel instability.
    $\bm q$ is close to $\kappa$ throughout the density-wave region.}
    \label{fig:qvec}
\end{SCfigure}
The leading channel ($\mathcal D$ or $\mathcal P$) as well as its eigenvalues/eigenvectors are used to classify the instability predicted by FRG. When $\mathcal P$ is leading, we always find $\bm q_P = 0$ and classify the instability by its $C_{3z}$ eigenvalue, i.e., the $A_1$, $E^+$, and $E^-$ irreps.
For runs where $\mathcal D$ is leading, we use the momentum $\bm q$ and the site/bond content of the eigenvector.
For the full phase diagram, we show this momentum dependence of particle--hole instabilities in \cref{fig:qvec}.

The phase diagram \cref{fig:PhaseDiagram} is sampled for $\theta = 3.25^\circ\ldots4.35^\circ$ in steps of $0.05^\circ$, and $\nu_\mathrm{hole}=0\ldots1$ in steps of $0.02$. Given the bosonic momentum grid of $48\times48$ points in the primitive zone, the $\bm q$ spacing in \cref{fig:qvec} is resolved to $|\bm b|/48$ (with $\bm b$ a moir\'e reciprocal lattice vector). Since $\bm q=\kappa$ is part of the mesh, deviations from $\kappa$ are resolved and not grid artifacts.

\begin{SCfigure}
    \centering
    \includegraphics{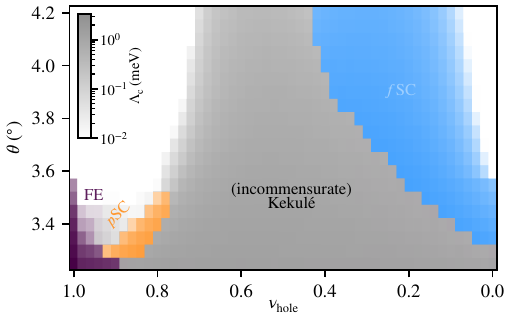}
    \caption{Phase diagram with the projected interaction restricted to its density-density part.}
    \label{fig:phase-dd}
\end{SCfigure}
For demonstration purposes, we also include the density-density restricted phase diagram in \cref{fig:phase-dd}. It uses identical settings, but only the density-density part of the projected interaction is kept. The phases are qualitatively similar; there is an overall increase in ordered states.

\begin{SCfigure}
    \centering
    \includegraphics{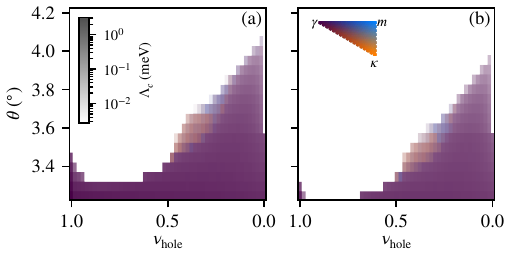}
    \caption{Phase diagram with zero form-factor distance (``IOBI'' approximation) for (a)~only the density-density interactions in the Wannier basis and (b)~the full Coulomb interaction projected onto the Wannier basis, of which all elements are kept that are \emph{representable} as zero-form-factor elements, either in their direct or in their exchange parametrization.}
    \label{fig:pd_iobi}
\end{SCfigure}
\Cref{fig:pd_iobi} shows the IOBI phase diagram, which reduces the TU form-factor range to on-site only (``zero bond length''{}), but otherwise uses the same mesh and flow settings, for $\theta = 3.25^\circ\ldots4.20^\circ$.
Panel~(a) uses the bare density-density interaction, and panel~(b) the effective density-density interaction: the full $V^\infty$ projected with $\mathbb D$, of which the on-site form-factor block is kept. This includes the exchange partners of non-density elements that project onto on-site densities, i.e., every element that is representable with on-site form factors in either its direct or its exchange parametrization.

\subsection{Attractive operators $O_x$ ($\mathrm{BO+Kek}$, $\mathrm{FE+Kek}$)}
\label{sec:bo-fe-kek}
\begin{figure}
    \centering
    \includegraphics{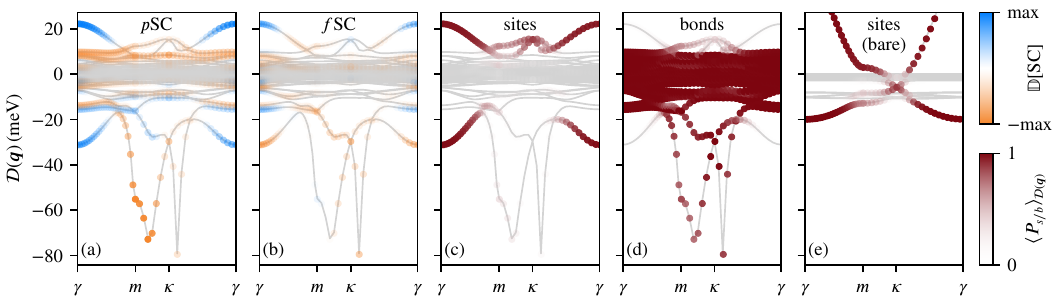}
    \caption{Projection of the two superconducting orders ($\theta=3.55^\circ$, $\nu_\mathrm{hole}=0.76$) onto the states of the particle-hole channel (a,b). We build the $\mathcal P$-channel projector onto the respective eigenvector ($p$SC, $f$SC) and transform it to the $\mathcal D$-channel representation, $\mathbb D[\mathrm{SC}]$. We then diagonalize the full vertex written in the $\mathcal D$ channel, $D(\bm q) = u^\dagger(\bm q)\, e(\bm q)\, u(\bm q)$, and build the energy-weighted expectation value $X(\bm q) = u^\dagger(\bm q)\, \mathbb D[\mathrm{SC}]\, u(\bm q)\, e(\bm q)$, which is shown as the color of the ``bands''{}. Orange (negative) means attractive in the corresponding superconducting state, blue (positive) repulsive. Panels (c,d) display the site and bond content of the full vertex in the $\mathcal D$ channel, panel (e) the site content of the bare vertex. The states at $\bm q\approx\gamma$ can be identified with those of the bare vertex: the attractive one is the FE state, the repulsive one the uniform charge density. Hence, the support of the $p$SC state on attractive $\mathcal D$-channel states, $\mathcal D(\bm q) < 0$, lies exclusively in the bond sector, compare (a,c,d). The $f$SC state is attracted by the FE fluctuations, but this attraction is entirely canceled by the repulsion from the uniform charge state [topmost band at $\gamma$ in panel~(c)] and its exchange partner, a uniform bond-order state [second-lowest band at $\gamma$ in panel~(c)]. The decisive fluctuations therefore also lie in the bond sector.}
    \label{fig:overlap}
\end{figure}
\begin{figure}
    \centering
    \includegraphics{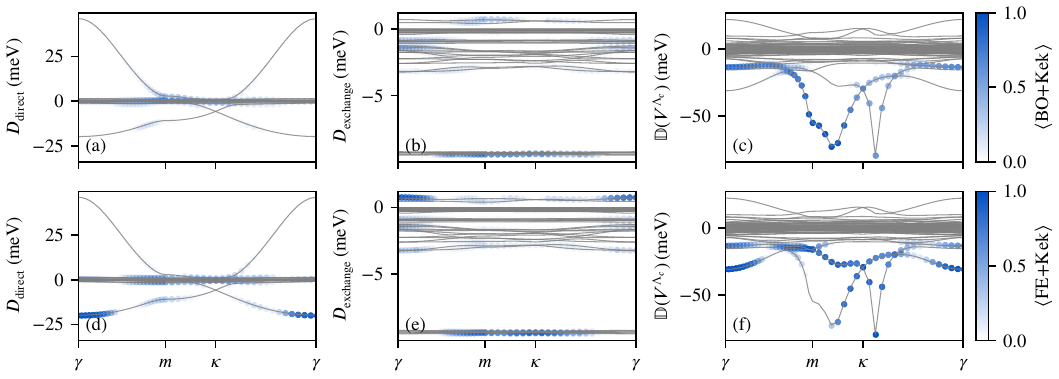}
    \caption{$\mathcal D$-channel ``bands''{} along the irreducible path at $\theta=3.55^\circ$, $\nu_\mathrm{hole}=0.76$, colored by their overlap $\braket{u_b(\bm q_D)|O_x(\bm q_D)|u_b(\bm q_D)}$ with the attractive operators of \cref{sec:bo-fe-kek}: $\mathrm{BO+Kek}$ ($O_{p\mathrm{SC}}$, top row) and $\mathrm{FE+Kek}$ ($O_{f\mathrm{SC}}$, bottom row), both constructed from $V^D$ at $\Lambda_c$. The columns show the bare vertex in direct form (its most local particle-hole form), the bare vertex in exchange form (the $\mathcal C=-\mathcal D$ part of $V^\infty$ projected with $\mathbb D$), and $V^D$ at $\Lambda_c$. The overlap of both operators with the bare vertex resides in its exchange part.}
    \label{fig:ovl-kek}
\end{figure}
We construct the attractive operators from the vertex at the final scale $\Lambda_c$ of the full flow at $\theta=3.55^\circ$, $\nu_\mathrm{hole}=0.76$. The pairing states $\ket{x}$, $x\in\{p\mathrm{SC},f\mathrm{SC}\}$, are eigenvectors of $V^P(\bm q_P=0)$ at $\Lambda_c$; $f$SC has the lowest eigenvalue and $p$SC the second-lowest. As in the main text, we represent each pairing state in the particle-hole channel by its pair projector
\begin{equation}
  P_x^D(\bm q_D)=\mathbb D\bigl[\mathbb P^{-1}[P_x(\bm q_P)]\bigr](\bm q_D),\qquad P_x(\bm q_P)=\ketbra{x}{x}\,\delta_{\bm q_P,0} \,.
\end{equation}
With the eigendecomposition $V^D(\bm q_D)=\sum_n e_n(\bm q_D)\,\ketbra{u_n(\bm q_D)}{u_n(\bm q_D)}$, mode $n$ contributes $\braket{u_n|P_x^D|u_n}\,e_n$ to the pairing interaction of state $x$.

The attraction operator is a weighted and smooth version of the projector $P_-$ of the main text, restricted to the lowest bands of $V^D$,
\begin{equation}
  S_x(\bm q_D)=h(\bm q_D)\,P_x^D(\bm q_D)\,h(\bm q_D),\qquad
  h(\bm q_D)=\sum_n\sqrt{g(e_n)\,\max(-e_n,0)}\;\ketbra{u_n}{u_n} ,
\end{equation}
where $g(e)=[1+e^{(e-e_c)/T}]^{-1}$ is a Fermi window with $e_c=-10.8\,\mathrm{meV}$ and $T=0.3\,\mathrm{meV}$ that selects the lowest bands. $S_x$ is positive exactly on those directions that are attractive both in the particle-hole channel (inside the window) and in the superconducting channel $x$. Since $S_x$ is built from matrices only, without reference to individual bands, it is smooth in $\bm q_D$, $C_{3z}$ covariant, and independent of band labels where bands inside the window cross.

\begin{figure}
    \centering
    \includegraphics{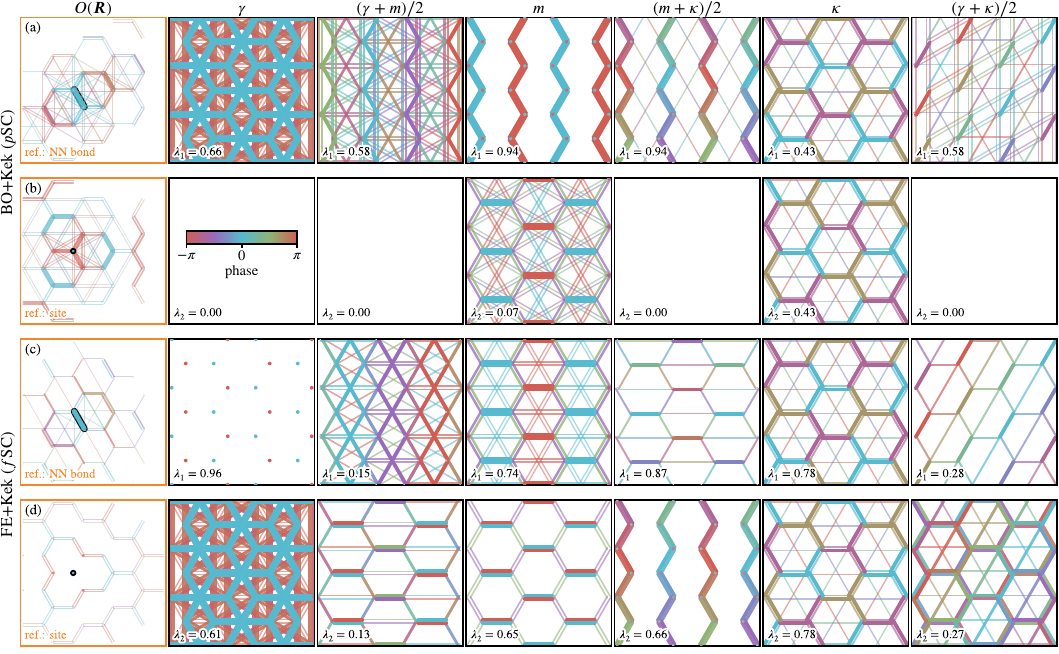}
    \caption{Real- and momentum-space representation of the attractive operators of \cref{fig:ovl-kek}: $\mathrm{BO+Kek}$ ($O_{p\mathrm{SC}}$) in rows (a,b) and $\mathrm{FE+Kek}$ ($O_{f\mathrm{SC}}$) in rows (c,d). The left column shows the real-space operator $O_x(\bm R)$, i.e., the coupling of a reference bilinear at the origin (black outline) to the nearby bilinears; the reference is the nearest-neighbor bond $A\to B$ in rows (a,c) and the density on site $A$ in rows (b,d). The remaining columns show the leading (a,c) and second (b,d) eigenvector of $O_x(\bm q_D)$ at $\gamma$, $(\gamma+m)/2$, $m$, $(m+\kappa)/2$, $\kappa$, and $(\gamma+\kappa)/2$, drawn as Bloch patterns $v\,e^{i\bm q_D\cdot\bm R}$, with the eigenvalue $\lambda$ given in the corner; at $\kappa$ the doublet is split into its $C_3$ partners. Bonds are drawn as lines and site densities as discs, with the width proportional to the amplitude and the color encoding the complex phase. For each except for the first column the top label indicates the $\bm q_D$ point where the Bloch sum is evaluated.}
    \label{fig:kek-rs}
\end{figure}

We turn $S_x$ into a soft projector onto the attractive subspace. With $S_x(\bm q_D)=\sum_\beta s_\beta(\bm q_D)\,\ketbra{v_\beta(\bm q_D)}{v_\beta(\bm q_D)}$ its eigendecomposition and $s_\mathrm{max}=\max_{\bm q_D,\beta}s_\beta(\bm q_D)$, we define
\begin{equation}
  O_x(\bm q_D)=\sum_\beta \phi\bigl(s_\beta(\bm q_D)/s_\mathrm{max}\bigr)\,\ketbra{v_\beta}{v_\beta},\qquad
  \phi(y)=1-e^{-\max(y,0)/y_0},\quad y_0=0.3 ,
\end{equation}
whose eigenvalues lie in $[0,1)$. The function $\phi$ saturates for strongly attractive directions and goes to zero continuously where the attraction ends, which avoids the jumps of a hard projector. We call $O_{p\mathrm{SC}}=\mathrm{BO+Kek}$ and $O_{f\mathrm{SC}}=\mathrm{FE+Kek}$; their overlap (content) is shown in \cref{fig:ovl-kek} (\cref{fig:kek-rs}).

In \cref{fig:glue,fig:cd-flow}, $\ket{x}$ and $O_x$ are taken at $\Lambda_c$ of the full flow and kept fixed along the flow under analysis. Panel~(a) of these figures shows the expectation value
\begin{equation}
  \langle O_x\rangle_\Lambda=\frac{\Tr\bigl(O_x\,V^D\bigr)}{\Tr\,O_x} ,
\end{equation}
with the trace over bilinear indices and $\bm q_D$ as in \cref{eq:fulltrace}. Panels~(b,c) (curves labeled ``op.'') show the glue that the $O_x$ sector supplies to its own pairing state, i.e., \cref{eq:fulltrace} with $O=O_x$,
\begin{equation}
  \mathcal D_x[O_x]=\Tr\bigl(P_x^D\,O_x\,V^D\,O_x\bigr) \,.
\end{equation}
Since attraction corresponds to negative values, both quantities are plotted with a minus sign, i.e., as $-\langle O_x\rangle_\Lambda$ and $-\mathcal D_x[O_x]$.

\subsection{Damping of the $\mathcal D$ channel}
\label{sec:damping}
\begin{SCfigure}
    \centering
    \includegraphics{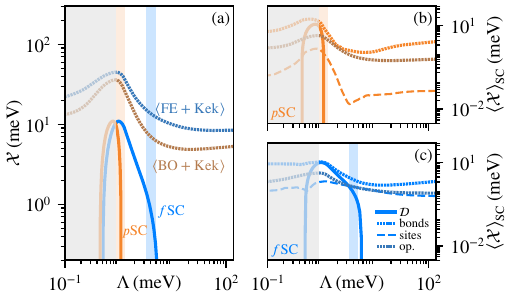}
    \caption{Pairing analysis of \cref{fig:glue} applied to the FRG flow at $\theta=3.55^\circ$, $\nu_\mathrm{hole}=0.76$ without the $\mathcal P$ channel, using the same pairing states $\ket{x}$ and operators $O_x$ as in \cref{fig:glue} (both taken at $\Lambda_c$ of the full flow). Panel~(a) shows the projected pairing interactions and the expectation values of $\mathrm{FE+Kek}$ and $\mathrm{BO+Kek}$; panels~(b,c) show the glue for $p$SC and $f$SC, split as in \cref{fig:glue}. Shading marks the onset regions of attraction in the two pairing channels. Without the $\mathcal P$ channel, the $\mathcal D$ channel would diverge, so it is damped by a soft clip of its eigenvalues (see text). The light-gray overlay covers the scales below the $p$SC onset region, where the clip acts strongly.}
    \label{fig:cd-flow}
\end{SCfigure}
Without the interchannel feedback between $\mathcal C$/$\mathcal D$ and $\mathcal P$, the $\mathcal D$ channel grows until it diverges.
We therefore damp the $\mathcal D$ channel with a soft clip that is applied after every Euler step at each $\bm q_D$ of the irreducible wedge.
We diagonalize the $\mathcal D$-channel contribution $\mathcal D^\Lambda(\bm q_D)$ to the vertex in the form-factor basis, $\mathcal D^\Lambda(\bm q_D)=\sum_n d_n(\bm q_D)\,\ketbra{u_n(\bm q_D)}{u_n(\bm q_D)}$, and replace it by $\mathcal D^\Lambda(\bm q_D)\to\sum_n f_c(d_n)\,\ketbra{u_n}{u_n}$ with
\begin{equation}
  f_c(d)=\frac{d}{\bigl(1+|d/c|^m\bigr)^{1/m}},\qquad m=8,\quad c=\frac12V_\mathrm{max}=15\,W_1 \,.
\end{equation}
Here, $W_1$ is the width of the topmost band and $V_\mathrm{max}=30\,W_1$ is the divergence threshold of the flow. The $\mathcal C$ channel is subsequently reset to $\mathcal C^\Lambda=-\mathcal D^\Lambda$, as required by crossing symmetry for spinless fermions.

The clip function $f_c$ is odd and monotonically increasing, so it leaves the eigenvectors and the ordering of the eigenvalues unchanged. For $|d|\ll c$ it reduces to the identity up to corrections of order $|d/c|^m$; at $|d|=c/2$ the relative change is only about $5\times10^{-4}$. For $|d|\gg c$ it saturates at $|f_c(d)|\to c$. All other flow settings are as in \cref{app:frg-details}: the flow starts at $\Lambda=V_\mathrm{max}$ and stops when the largest eigenvalue of $V^D$ exceeds $V_\mathrm{max}$, or when $\Lambda<\Lambda_\mathrm{min}=5\times10^{-4}\,W_1$.

At $\theta=3.55^\circ$, $\nu_\mathrm{hole}=0.76$, the clipped flow reaches $\Lambda_\mathrm{min}$ and the largest eigenvalue of $V^D$ stays below $V_\mathrm{max}$, see \cref{fig:cd-flow}.

\suppbibliography
\end{document}